\documentclass[10pt,conference]{IEEEtran}
\IEEEoverridecommandlockouts

\usepackage{cite}
\usepackage{amsmath,amssymb,amsfonts,amsthm}
\usepackage{algorithm}
\usepackage{algpseudocode}
\usepackage{graphicx}
\usepackage{textcomp}
\usepackage{xcolor}
\usepackage{bm}
\usepackage{subfigure}

\usepackage{acronym}

\usepackage{tikz}
\usetikzlibrary{positioning, arrows.meta, calc, shapes.geometric, decorations.pathmorphing}

\def\BibTeX{{\rm B\kern-.05em{\sc i\kern-.025em b}\kern-.08em
    T\kern-.1667em\lower.7ex\hbox{E}\kern-.125emX}}

\newtheorem{remark}{Remark}

\newcommand{\norm}[1]{\left\lVert#1\right\rVert}

\newcommand{\thn}[1]{ {#1^{\rm{th} } } }

\newcommand{\snr}{{\rm{SNR}}}

\newcommand{\bxidelta}{ \bxi_{\Delta} }
\newcommand{\bxideltap}{ \bxidelta^{(P)} }
\newcommand{\bxideltapp}{ \bxi_{\Delta,p} }

\newcommand{\bxideltahatp}{ \bxihat_{\Delta}^{\,(P)} }

\newcommand{\llrlog}{\mathcal{L}^{\rm{log}}}

\newcommand{\projnull}[1]{\boldsymbol{\Pi}^{\perp}_{#1}}

\newcommand{\alphahat}{ \widehat{\alpha} }

\newcommand{\alphab}{ \boldsymbol{\alpha}}
\newcommand{\alphabhat}{ \widehat{\alphab} }

\newcommand{\fdb}{ f_{\rm{3dB}} }

\newcommand{\realp}[1]{ \Re \left\{#1\right\}  }
\newcommand{\imp}[1]{ \Im \left\{#1\right\}  }

\newcommand{\diag}[1]{ {\rm{diag}}\left(#1\right)  }

\newcommand{\blkdiag}[1]{ {\rm{blkdiag}}\left(#1\right)  }

\newcommand{\Imatrix}{{ \boldsymbol{\mathrm{I}} }}

\newcommand{\btau}{ \bm{\tau} }

\newcommand{\btauhat}{ \widehat{\btau} }

\newcommand{\btauhatp}{ \btauhat^{(P)} }

\newcommand{\bxihatp}{ \bxihat^{\,(P)} }

\newcommand{\bxip}{ \bxi^{(P)} }

\newcommand{\nuhat}{{ \widehat{\nu} }}
\newcommand{\tauhat}{{ \widehat{\tau} }}

\newcommand{\boldone}{{ {\boldsymbol{1}} }}

\newcommand{\Pmax}{{ P_{\rm{max}} }}

\newcommand{\boldY}{ \mathbf{Y} }

\newcommand{\boldX}{ \mathbf{X} }

\newcommand{\boldR}{ \mathbf{R} }

\newcommand{\qq}{ \mathbf{q} }
\newcommand{\yy}{ \mathbf{y} }

\newcommand{\yyp}{ \yy^{(P)} }

\newcommand{\boldPhi}{ \mathbf{\Phi} }

\newcommand{\boldPhihat}{ \widehat{\mathbf{\Phi}} }

\newcommand{\boldXi}{ \mathbf{\Xi} }

\newcommand{\boldUps}{ \mathbf{\Upsilon} }
\newcommand{\boldUpsb}{ \overline{\boldUps}}
\newcommand{\boldUpsbb}{ \overline{\overline{\boldUps}}}

\newcommand{\bxi}{ \boldsymbol{\xi} }
\newcommand{\bxihat}{ \widehat{\bxi} }

\newcommand{\realset}[2]{ \mathbb{R}^{#1 \times #2}  }

\newacro{OFDM}[OFDM]{orthogonal frequency division multiplexing}
\newacro{ISAC}[ISAC]{integrated sensing and communications}
\newacro{PN}[PN]{phase noise}
\newacro{ICI}[ICI]{inter-carrier interference}
\newacro{CPE}[CPE]{common phase error}
\newacro{SNR}[SNR]{signal-to-noise ratio}
\newacro{OMP}[OMP]{orthogonal matching pursuit}
\newacro{MAP}[MAP]{maximum a posteriori}
\newacro{ISAA}[ISAA]{iterated small angle approximation}
\newacro{FDR}[FDR]{false discovery rate}
\newacro{RMSE}[RMSE]{root mean square error}
\newacro{AWGN}[AWGN]{additive white Gaussian noise}
\newacro{CP}[CP]{cyclic prefix}
\newacro{TX}[TX]{transmit}
\newacro{RX}[RX]{receive}
\newacro{FRO}[FRO]{free-running oscillator}
\newacro{CG}[CG]{conjugate gradient}
\newacro{RF}[RF]{radio frequency}

\newtheorem{lemma}{Lemma}
    
\begin{document}

\setlength\abovedisplayskip{4pt plus 2pt minus 2pt}%
\setlength\belowdisplayskip{4pt plus 2pt minus 2pt}%
\setlength\abovedisplayshortskip{2pt plus 2pt minus 2pt}%
\setlength\belowdisplayshortskip{2pt plus 2pt minus 2pt}%

\bstctlcite{IEEEexample:BSTcontrol}

\title{Successive Multi-Target Detection in OFDM ISAC Systems Under Phase Noise
}

\author{
\IEEEauthorblockN{
Mohammad Mahdi Mojahedian\textsuperscript{$\ast$},
Musa Furkan Keskin\textsuperscript{$\ast$},
Fan Liu\textsuperscript{$\dagger$},
Visa Koivunen\textsuperscript{$\ddagger$},
Henk Wymeersch\textsuperscript{$\ast$}}
\IEEEauthorblockA{
\textsuperscript{$\ast$}Department of Electrical Engineering, Chalmers University of Technology, SE 41296 Gothenburg, Sweden\\
\textsuperscript{$\dagger$}School of Information Science and Engineering, Southeast University, No.~2 SEU Road, Nanjing 210096, China\\
\textsuperscript{$\ddagger$}Department of Signal Processing and Acoustics, Aalto University, FI 00076 Aalto, Finland}
\thanks{This work is supported by MSCA-PF grant 101155121 (SAILS-6G), the SNS JU project 6G-DISAC under the EU's Horizon Europe research and innovation Program under Grant Agreement No.~101139130 and the Swedish Research Council (VR) through the project 6G-PERCEF under Grant 2024-04390. Fan Liu's work was supported in part by the National Natural Science Foundation of China (NSFC) under Grant 62522107.}
}



\maketitle


\begin{abstract}
As integrated sensing and communications (ISAC) systems scale to higher frequencies, oscillator phase noise (PN) emerges as a severe performance-degrading impairment. In orthogonal frequency division multiplexing (OFDM) radar, PN-induced inter-carrier interference (ICI) from strong targets creates a dense interference floor that masks weaker echoes. Conventional 2D-FFT processing and standard interference cancellation fail under these conditions, yielding spurious detections and missed targets. To address this, we propose a multi-target detection algorithm based on the orthogonal matching pursuit (OMP) framework. By integrating a hybrid maximum likelihood/maximum a posteriori (ML/MAP) estimator in a monostatic setting with a shared noisy local oscillator, the algorithm jointly estimates the delay, Doppler, and target-specific differential PN realization, enabling the precise reconstruction and cancellation of strong-target ICI footprints. Simulations confirm that the proposed PN-aware OMP algorithm effectively suppresses interference, reduces spurious detections, and successfully identifies weak targets that traditional methods fail to detect.
\end{abstract}



\section{Introduction}
\label{sec:introduction}

With the evolution of 6G wireless networks, there is a clear shift toward utilizing higher frequency bands, such as millimeter-wave (mmWave) and terahertz (THz). While these frequencies provide massive bandwidth for high-speed data transmission and high-resolution environmental sensing \cite{SPM_JRC_2019,du2025toward,gonzalez2025six}, they simultaneously suffer from severe path loss that restricts overall coverage areas and surveillance volumes. This convergence of capabilities, known as \ac{ISAC}, allows future networks to leverage unified hardware and shared spectrum to simultaneously communicate and act as intelligent radar systems \cite{RadCom_Proc_IEEE_2011,jointRadCom_review_TCOM,liu2022integrated,gonzalez2025six,dong2025communication}. Crucially, \ac{OFDM}, the foundational waveform of 4G, 5G, Wi-Fi, and emerging 6G systems, is highly suitable for \ac{ISAC} \cite{gonzalez2025six,du2025toward,keskin2025fundamental}. Its inherent advantages, including multipath resilience and high spectral efficiency, eliminate the need for dedicated radar waveforms, simplifying transceiver design and reducing costs \cite{RadCom_Proc_IEEE_2011,braun2014ofdm}.

However, as systems push into mmWave and sub-terahertz bands to achieve high sensing resolution, the performance of \ac{OFDM}-based \ac{ISAC} systems becomes increasingly vulnerable to \ac{RF} hardware impairments. Among these, oscillator \ac{PN} constitutes a particularly severe bottleneck. \ac{PN} corrupts the phase of the transmitted and received signals, destroying the orthogonality of the \ac{OFDM} subcarriers. This loss of orthogonality introduces \ac{CPE} and, more detrimentally, \ac{ICI} \cite{armada2001understanding}. While CPE merely rotates the signal constellation, the noise-like \ac{ICI} severely degrades the effective signal-to-interference-plus-noise ratio (SINR), damaging both communication throughput and radar detection capabilities.

\begin{figure}[t]
    \centering
    \resizebox{\columnwidth}{!}{
        \input{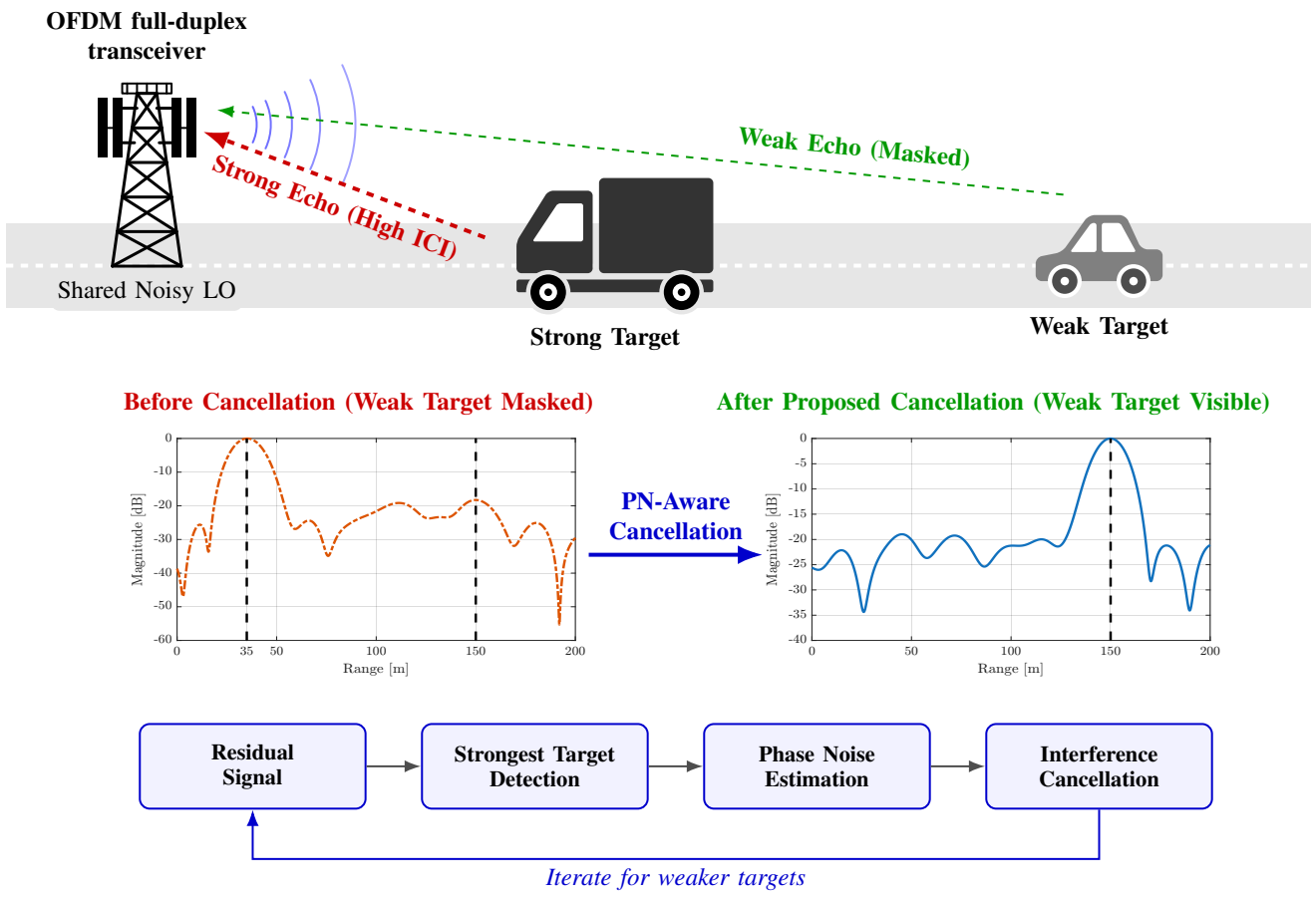} 
    }
    \caption{Conceptual overview of the proposed multi-target \ac{OFDM} \ac{ISAC} system. (Top) A strong target generates severe \ac{PN}-induced \ac{ICI}, masking the weaker target. (Middle) Range profiles illustrating the near-far masking problem and the unmasking of the weak echo using the proposed method. (Bottom) Flowchart of the proposed iterative \ac{PN}-aware \ac{OMP} algorithm.}
    \label{fig:conceptual_overview}
\end{figure}

While the mitigation of \ac{PN} is well-studied in communications, its impact on \ac{OFDM} radar, including elevated noise floors and Doppler artifacts \cite{OFDM_JRC_PN_JLT_2022, SC_OFDM_PN, OFDM_PN_2024}, has only recently been addressed. Notably, for monostatic sensing scenarios, a model-based framework was proposed in \cite{keskin2023monostatic} to jointly estimate the delay, Doppler, and underlying \ac{PN} via an \ac{ISAA}, successfully restoring parameter estimation accuracy for a single target. However, in realistic multi-target vehicular environments \cite{du2025toward}, strong radar returns generate dense \ac{ICI} that scales with received power, creating an elevated interference floor that easily masks weaker, distant targets. This near-far masking problem is conceptually illustrated in Fig.~\ref{fig:conceptual_overview}. This severe masking effect renders both standard 2D-FFT processing and conventional interference cancellation highly inadequate.

To fill this critical gap, this paper proposes a novel iterative multi-target detection and parameter estimation algorithm for monostatic \ac{OFDM} \ac{ISAC} systems impaired by severe \ac{PN}. The main contributions of this paper are summarized as follows: i) we formulate a multi-target \ac{OFDM} radar signal model that explicitly incorporates the multiplicative, delay-dependent \ac{PN} matrices associated with monostatic transceivers; ii) we propose an \ac{OMP}-based successive interference cancellation algorithm that advances beyond single-target models by incorporating cross-target \ac{PN} correlations. Specifically, we utilize a conditional \ac{MAP} estimator to accurately track the \ac{PN} realizations, enabling the precise reconstruction and subtraction of the true \ac{ICI} footprint; and iii) we demonstrate through Monte Carlo simulations that conventional phase-noise-ignorant methods suffer from spurious detections and severe range estimation errors due to \ac{PN} induced uncompensated \ac{ICI}. In contrast, the proposed algorithm successfully cancels strong-target \ac{ICI}, restoring detection probability and estimation accuracy for weak targets.\footnote{Notation: Scalars, vectors, and matrices are denoted by non-bold, bold lowercase, and bold uppercase letters, respectively. The superscripts $(\cdot)^\mathsf{T}$ and $(\cdot)^\mathsf{H}$ denote the transpose and Hermitian transpose. The Hadamard (element-wise) product is denoted by $\odot$. $\mathrm{vec}(\cdot)$ represents the vectorization operator, and $\mathrm{diag}(\mathbf{a})$ forms a diagonal matrix with the vector $\mathbf{a}$ on its main diagonal. The Frobenius norm is denoted by $\|\cdot\|_F$.}


\section{System Model}
\label{sec:system_model}

We consider a monostatic \ac{OFDM}-based \ac{ISAC} transceiver. The system operates in full-duplex mode, where sufficient isolation is assumed between the transmit (TX) and receive (RX) antennas to prevent self-interference. The transceiver utilizes a shared, non-ideal local oscillator impaired by \ac{PN} for both upconversion and downconversion.

\subsection{Transmit Signal Model}
Consider an \ac{OFDM} transmission block that comprises $N$ subcarriers and spans $M$ consecutive symbols. Let $T$ represent the active symbol duration, which establishes a subcarrier spacing of $\Delta f = 1/T$. To eliminate inter-symbol interference, a \ac{CP} of length $T_{\mathrm{cp}}$ is inserted at the beginning of each symbol. Thus, an \ac{OFDM} symbol has duration $T_{\mathrm{sym}} = T + T_{\mathrm{cp}}$. Over the entire frame, the baseband continuous-time signal is $s(t) = \sum_{m=0}^{M-1} s_m(t)$, in which the $\thn{m}$ individual symbol is formulated as:
\begin{equation}
    s_m(t) = \frac{1}{\sqrt{N}} \sum_{n=0}^{N-1} x_{n,m} e^{j 2\pi n \Delta f t} \mathrm{rect}\left(\frac{t - m T_{\mathrm{sym}}}{T_{\mathrm{sym}}}\right).
\end{equation}
In this expression, $\mathrm{rect}(\cdot)$ defines a standard rectangular windowing function, while $x_{n,m}$ specifies the complex data mapped to the $\thn{n}$ subcarrier during the $\thn{m}$ time slot. During RF upconversion to the carrier frequency $f_c$, the local oscillator introduces a time-varying \ac{PN} impairment, denoted by the random process $\phi(t)$. Therefore, the actual transmitted passband signal takes the form $\tilde{s}(t) = \Re\left\{ s(t) e^{j(2\pi f_c t + \phi(t))} \right\}$.

\subsection{Receive Signal Model}
We assume a sensing environment with $K$ point targets in the far-field. Each target $k \in \{0, \dots, K-1\}$ is characterized by a round-trip delay $\tau_k$, a normalized Doppler shift $\nu_k = 2 v_k / c$ (where $v_k$ is the radial velocity and $c$ is the speed of light), and a complex channel gain $\alpha_k$ accounting for path loss and radar cross-section. 

The backscattered signal is downconverted using the same noisy local oscillator. Under standard \ac{OFDM} radar assumptions ($\max_k\tau_k \leq T_{\mathrm{cp}}$ and narrowband signaling), the resulting complex baseband signal is \cite{SPM_PN_2019,keskin2023monostatic}:
\begin{equation}
\label{eq:rx_continuous}
    y(t) = \sum_{k=0}^{K-1} \alpha_k s(t - \tau_k) e^{-j 2\pi f_c \tau_k} e^{j 2\pi f_c \nu_k t} w(t, \tau_k),
\end{equation}
where the multiplicative \ac{PN} term is given by $w(t, \tau_k) \triangleq e^{-j\xi(t, \tau_k)}$, with $\xi(t, \tau_k) \triangleq \phi(t) - \phi(t-\tau_k)$. 

Because the transceiver is monostatic, the effective \ac{PN} process at the receiver is the difference between the current oscillator phase and the delayed oscillator phase. For a \ac{FRO}, the underlying \ac{PN} $\phi(t)$ is modeled as a Wiener process with variance $\sigma_\phi^2(t)$ \cite{keskin2023monostatic}. Consequently, the differential \ac{PN} process $\xi(t, \tau)$ is a zero-mean Gaussian process \cite{PN_2006} with variance $\sigma_\xi^2(\tau) = 4\pi f_{\mathrm{3dB}} |\tau|$, where $\fdb$ denotes the oscillator $3$-dB bandwidth \cite[Sec. V]{demir2006computing}.

\subsection{Fast-Time/Slow-Time Representation}
At the receiver, the CP is discarded, and the signal in \eqref{eq:rx_continuous} is sampled at $t = m T_{\mathrm{sym}} + T_{\mathrm{cp}} + \ell T/N$ for the fast-time index $\ell \in \{0, \dots, N-1\}$ and slow-time index $m \in \{0, \dots, M-1\}$. 

Let $\mathbf{b}(\tau) \triangleq [1, e^{-j 2\pi \Delta f \tau}, \dots, e^{-j 2\pi (N-1) \Delta f \tau}]^\mathsf{T}$ and $\mathbf{c}(\nu) \triangleq [1, e^{-j 2\pi f_c T_{\mathrm{sym}} \nu}, \dots, e^{-j 2\pi f_c (M-1) T_{\mathrm{sym}} \nu}]^\mathsf{T}$ represent the frequency-domain (delay) and slow-time (Doppler) steering vectors, respectively. Aggregating the samples into an $N \times M$ matrix yields the discrete-time observation model \cite{MIMO_OFDM_ICI_JSTSP_2021}:
\begin{equation}
\label{eq:matrix_model}
    \mathbf{Y} = \sum_{k=0}^{K-1} \alpha_k \mathbf{W}_k \odot \mathbf{F}_N^\mathsf{H} \left( \mathbf{X} \odot \mathbf{b}(\tau_k)\mathbf{c}^\mathsf{H}(\nu_k) \right) + \mathbf{Z},
\end{equation}
where $\odot$ denotes the Hadamard product, $\mathbf{F}_N$ is the unitary DFT matrix, $\mathbf{X} \in \mathbb{C}^{N \times M}$ contains the transmitted data symbols, and $\mathrm{vec}(\mathbf{Z}) \sim \mathcal{CN}(\mathbf{0}, 2\sigma^2 \mathbf{I})$ represents the \ac{AWGN}. The matrix $\mathbf{W}_k \in \mathbb{C}^{N \times M}$ contains the sampled realizations of the multiplicative \ac{PN} process $w(t, \tau_k)$ for the $\thn{k}$ target.

\subsection{Phase Noise Statistics in Multi-Target Scenarios}
Let $\boldsymbol{\xi}_k \in \mathbb{R}^{NM \times 1}$ denote the vectorized \ac{PN} angles corresponding to the $\thn{k}$ target, such that $\mathrm{vec}(\mathbf{W}_k) = e^{-j \boldsymbol{\xi}_k}$. In a multi-target environment, because the transceiver is monostatic and utilizes a single shared oscillator, the \ac{PN} processes affecting different targets are both statistically correlated and delay-dependent. Let $\boldsymbol{\xi} = [\boldsymbol{\xi}_0^\mathsf{T}, \dots, \boldsymbol{\xi}_{K-1}^\mathsf{T}]^\mathsf{T} \in \mathbb{R}^{NMK \times 1}$ denote the concatenated vector of all \ac{PN} components. This combined vector follows a multivariate Gaussian distribution:
\begin{equation}
\label{eq:joint_pn_dist}
    \boldsymbol{\xi} \sim \mathcal{N}(\mathbf{0}, \mathbf{R}(\boldsymbol{\tau})),
\end{equation}
where $\boldsymbol{\tau} = [\tau_0, \dots, \tau_{K-1}]^\mathsf{T}$. The joint covariance matrix $\mathbf{R}(\boldsymbol{\tau}) \in \realset{NMK}{NMK}$ is composed of $K \times K$ blocks of size $NM \times NM$. The diagonal blocks $\mathbf{R}(\tau_k)\in \realset{NM}{NM}$ represent the marginal covariance of a single target and have a symmetric Toeplitz-block Toeplitz structure. As derived in \cite{keskin2023monostatic}, the entries of these blocks are populated by sampling the autocorrelation function of the differential \ac{PN} process:
\begin{align}
\label{eq_exp_xi2}
     R_{\xi\xi}(\Delta t, \tau) &\triangleq \mathbb{E} \big[ \xi(t+\Delta t, \tau)  \xi(t, \tau) \big] \nonumber \\ 
     &= \frac{ \sigma_\xi^2(\tau+\Delta t) + \sigma_\xi^2(\tau-\Delta t) }{2} - \sigma_\xi^2(\Delta t).
\end{align}
The off-diagonal blocks, representing the cross-correlation between targets with delays $\tau_{k_1}$ and $\tau_{k_2}$, are governed by the following Lemma.

\begin{lemma}
\label{lemma:cross_corr}
The cross-correlation function of the differential \ac{PN} process $\xi(t, \tau)$ is given by:
\begin{align}
    R_{\xi\xi}(\Delta t, \tau_1, \tau_2) &\triangleq \mathbb{E}[\xi(t_1, \tau_1)\xi(t_2, \tau_2)] \nonumber \\
    &= \frac{1}{2}\Big[ \sigma_\xi^2(\Delta t - \tau_1) + \sigma_\xi^2(\Delta t + \tau_2) \nonumber \\
    &\qquad - \sigma_\xi^2(\Delta t) - \sigma_\xi^2(\Delta t - \tau_1 + \tau_2) \Big],
\end{align}
where $\Delta t \triangleq t_1 - t_2$ is the time difference.
\end{lemma}
\begin{IEEEproof}
The proof follows from expanding the expectation of the product of the two differential processes: $\mathbb{E}[(\phi(t_1) - \phi(t_1-\tau_1))(\phi(t_2) - \phi(t_2-\tau_2))]$. Distributing the terms and substituting the autocorrelation function of the underlying Wiener process, $R_{\phi\phi}(t_1, t_2) = \frac{1}{2}[\sigma_\phi^2(t_1) + \sigma_\phi^2(t_2) - \sigma_\xi^2(t_1 - t_2)]$, directly yields the result.
\end{IEEEproof}

As observed from \eqref{eq:matrix_model}, the presence of the \ac{PN} matrices $\mathbf{W}_k$ deteriorates subcarrier orthogonality, causing severe \ac{ICI} \cite{OFDM_ICI_TVT_2017,ICI_OFDM_TSP_2020,MIMO_OFDM_ICI_JSTSP_2021}. Due to the shared oscillator, the \ac{ICI} generated by a strong target is intrinsically correlated with the phase variations of a weak target. Therefore, robust multi-target detection requires not only sequentially estimating $\{\tau_k, \nu_k, \alpha_k\}$, but also jointly tracking the correlated nuisance parameters $\boldsymbol{\xi}_k$ using the joint covariance structure in \eqref{eq:joint_pn_dist}.


\section{Successive Multi-Target Mitigation Algorithm}
\label{sec:mitigation_algorithm}

To address the multi-target problem in \eqref{eq:matrix_model}, we adopt an \ac{OMP}-based successive interference cancellation framework. Let $\yy \triangleq \mathrm{vec}(\mathbf{Y})\in\mathbb{C}^{NM \times 1}$, with $\yy^{(0)} = \yy$. At iteration $P$, the algorithm operates on the residual $\yyp$ and i) detects and refines the strongest remaining target while estimating its \ac{PN}, ii) jointly updates the gains and \ac{PN} estimates of all detected targets, and iii) subtracts their reconstructed contributions to form the next residual $\mathbf{y}^{(P+1)}$.

\subsection{Single-Target Detection via Conditional MAP Ratio Test}\label{sec_single_det}
To detect the strongest remaining target, we formulate a hybrid ML/MAP ratio test, treating the target delay, Doppler, and channel gain as deterministic parameters, and the \ac{PN} realization as a random parameter incorporating a \ac{PN} prior. Because the \ac{PN} processes across different targets are correlated (as established in \eqref{eq:joint_pn_dist}), the \ac{PN} estimates of the $P$ previously detected targets, denoted as $\bxihatp$, provide statistical side-information for the next target.

Using standard multivariate Gaussian conditioning, the distribution of the \ac{PN} for a new candidate target at delay $\tau$, conditioned on the estimates of the $P$ previously detected targets $\bxihatp \in \mathbb{R}^{NMP \times 1}$, becomes $(\boldsymbol{\xi} \mid \boldsymbol{\xi}^{(P)} = \bxihatp) \sim \mathcal{N}(\boldsymbol{\mu}^{(P)}(\tau), \boldsymbol{\Sigma}^{(P)}(\tau))$. The iteration-dependent conditional mean $\boldsymbol{\mu}^{(P)}(\tau) \in \mathbb{R}^{NM \times 1}$ and covariance $\boldsymbol{\Sigma}^{(P)}(\tau) \in \mathbb{R}^{NM \times NM}$ are computed using the block components of the joint covariance matrix $\mathbf{R}$. We aim to solve the following conditional \ac{MAP} optimization problem:
\begin{align}\label{eq_hybrid_ml_map}
    ( \tauhat, \nuhat, \alphahat, \bxihat ) &= \arg\min_{\tau, \nu, \alpha, \boldsymbol{\xi}} \Bigg\{ \frac{\big\|\mathbf{y}^{(P)} - \alpha\boldsymbol{\Xi}\mathbf{q}(\tau, \nu)\big\|^2}{\sigma^2}\nonumber\\
    &\quad+ (\boldsymbol{\xi} - \boldsymbol{\mu}^{(P)}(\tau))^{\mathsf{T}} \boldsymbol{\Sigma}^{(P)}(\tau)^{-1} (\boldsymbol{\xi} - \boldsymbol{\mu}^{(P)}(\tau))\nonumber\\
    &\quad+ \log\det\boldsymbol{\Sigma}^{(P)}(\tau) \Bigg\}~,
\end{align}
where $\mathbf{q}(\tau, \nu) \triangleq \mathrm{vec}\big( \mathbf{F}_N^{\mathsf{H}} ( \mathbf{X} \odot \mathbf{b}(\tau)\mathbf{c}^{\mathsf{H}}(\nu) ) \big)$ is the length-$NM$ complex-valued vectorized signal component without \ac{PN}, and $\boldsymbol{\Xi} \triangleq \mathrm{diag}(e^{-j\boldsymbol{\xi}})$. For a given $\bxi$, the optimal channel gain $\alpha$ is readily obtained via least-squares:
\begin{align}\label{eq_alpha_hat}
    \alphahat = \frac{\qq^\mathsf{H}(\tau, \nu) \boldXi^\mathsf{H} \yyp  }{ \qq^\mathsf{H}(\tau, \nu) \boldXi^\mathsf{H} \boldXi \qq(\tau, \nu)  } = \frac{\qq^\mathsf{H}(\tau, \nu) \boldXi^\mathsf{H} \yyp   }{ \norm{\boldX}_F^2  } ~.
\end{align}

Substituting \eqref{eq_alpha_hat} back into \eqref{eq_hybrid_ml_map} yields the \ac{MAP} ratio test statistic $\mathcal{L}^{\log}(\mathbf{y}^{(P)})$, where the data-dependent term simplifies to $\sigma^{-2}\mathbf{y}^{(P)\mathsf{H}}\boldsymbol{\Xi}\boldsymbol{\Pi}_{\mathbf{q}}^{\perp}\boldsymbol{\Xi}^{\mathsf{H}}\mathbf{y}^{(P)}$, and $\boldsymbol{\Pi}_{\mathbf{q}}^{\perp}\triangleq\mathbf{I}-\mathbf{q}\mathbf{q}^{\mathsf{H}}/\|\mathbf{X}\|_F^2$ is the orthogonal null-space projector. Due to the non-linearity of $\boldsymbol{\Xi}$, we iteratively solve for $\boldsymbol{\xi}$ and $(\tau,\nu)$ using the \ac{ISAA} derived in \cite{keskin2023monostatic}. If the maximized test statistic exceeds a predefined threshold $\eta$, the target is declared detected.\footnote{The threshold is determined by evaluating the MAPRT under the null hypothesis ($\mathcal{H}_0$) in an ideal, phase-noise-free regime. Using the union bound over $NM$ independent delay-Doppler resolution cells, a threshold of $\eta = -\ln(P_{\mathsf{FA}}/NM)$ ensures a target global false alarm rate of $P_{\mathsf{FA}}$.}

\subsection{Joint Parameter Update of Detected Targets}
To prevent error propagation during sequential cancellation, standard \ac{OMP} dictates that the channel gains and \ac{PN} realizations of all $P$ currently detected targets must be jointly updated using the original observation $\yy$ \cite{mallat1993matching}. We formulate the joint hybrid ML/\ac{MAP} estimator as:
\begin{align}\label{eq_channel_gain_omp2}
   & \mathop{\mathrm{min}}\limits_{ \alphab^{(P)}, \bxip } \frac{\norm{ \yy - \boldPhi^{(P)} \alphab^{(P)} }^2}{\sigma^2}
    + (\bxip)^\mathsf{T} \boldR(\btauhatp)^{-1} \bxip   ~,
\end{align}
where the aggregated dictionary matrix is defined as 
\begin{align} \label{eq_dict_matrix}
\boldPhi^{(P)} \triangleq \left[ \boldXi_0 \qq(\tauhat_0, \nuhat_0) \, \dots \, \boldXi_{P-1} \qq(\tauhat_{P-1}, \nuhat_{P-1}) \right]~,
\end{align} 
with $\boldsymbol{\Xi}_p \triangleq \mathrm{diag}(e^{-j\bxi_p})$ representing the \ac{PN} matrix of the $\thn{p}$ detected target, and the vector of channel gains is $\alphab^{(P)} \triangleq [ \alpha_0 \, \dots \, \alpha_{P-1} ]^\mathsf{T}$.

Assuming full column-rank, the optimal channel gains obtained by least squares are
\begin{align}
\label{eqn:opt_channel_gains}
\alphabhat^{(P)}  =  \left(\big(\boldPhi^{(P)}\big)^\mathsf{H} \boldPhi^{(P)} \right)^{-1} \big(\boldPhi^{(P)}\big)^\mathsf{H}  \yy~. 
\end{align}
Substituting this back into \eqref{eq_channel_gain_omp2} yields the concentrated cost function:
\begin{align}\label{eq_channel_gain_omp3}
   & \mathop{\mathrm{min}}\limits_{  \bxip } ~  \frac{\yy^\mathsf{H} \projnull{\boldPhi^{(P)}} \yy}{\sigma^2} + (\bxip)^\mathsf{T} \boldR(\btauhatp)^{-1} \bxip    ~,
\end{align}
where $\mathbf{\Pi}_{\mathbf{\Phi}^{(P)}}^\perp$ is the orthogonal null-space projector. To facilitate the solution of \eqref{eq_channel_gain_omp3}, we introduce the following lemma.

\begin{lemma}\label{lemma_orth}
If distinct targets are resolved in delay and/or Doppler and the corresponding dimensions $N$ and/or $M$ are sufficiently large, then $(\boldPhi^{(P)})^\mathsf{H}\boldPhi^{(P)}\approx \norm{\boldX}_F^2\Imatrix$.
\end{lemma}
\begin{IEEEproof}
    The proof follows from the asymptotic orthogonality of the Fourier steering vectors \cite[Lemma~1]{MIMO_OFDM_ICI_JSTSP_2021}.
\end{IEEEproof}

Using Lemma~\ref{lemma_orth}, the null-space projection matrix decouples into the sum of individual projections:
\begin{align}\label{eq_null_approx3}
    \projnull{\boldPhi^{(P)}} \approx \sum_{p=0}^{P-1} \boldXi_p  \boldUps(\tauhat_p, \nuhat_p) \boldXi_p^\mathsf{H} ~,
\end{align}
where $\boldUps(\tau, \nu) \triangleq \frac{1}{P}\Imatrix - \frac{1}{\norm{\boldX}_F^2} \qq(\tau, \nu) \qq^\mathsf{H}(\tau, \nu)$. 

To linearize the \ac{PN}, we invoke the Small Angle Approximation (SAA) around the previous estimates $\bxihatp$, defining the residual as $\bxideltapp = \bxi_p - \bxihat_p$. This allows the approximation $\boldXi_p \approx \diag{e^{-j \bxihat_p} \odot (\boldone - j \bxideltapp)}$. Applying this to \eqref{eq_null_approx3} and \eqref{eq_channel_gain_omp3}, the non-linear objective becomes quadratic in the concatenated residual vector $\bxideltap$:
\begin{align}\label{eq_channel_gain_omp_approx3}
   \mathop{\mathrm{min}}\limits_{  \bxideltap } &~  \frac{1}{\sigma^2} \big(\boldone - j \bxideltap\big)^{\!\mathsf{T}}\,\boldUpsbb\,  \big(\boldone + j \bxideltap\big)  \nonumber \\
   &~+ (\bxideltap + \bxihatp)^\mathsf{T} \boldR(\btauhatp)^{-1}  (\bxideltap + \bxihatp)~,
\end{align}
where $\boldUpsbb \triangleq \blkdiag{\boldUpsb_0, \ldots, \boldUpsb_{P-1}}$, with
\begin{align}
\boldUpsb_p \triangleq \left( \diag{\yy}^\mathsf{H} \boldUps(\tauhat_p, \nuhat_p)  \diag{\yy} \right) \odot \left( e^{-j \bxihat_p} (e^{j \bxihat_p})^\mathsf{T}\right)~. 
\end{align}
The optimal closed-form estimate for the residual is:
\begin{align} \label{eq_pn_res_est_doppler}
    \bxideltahatp &= - \boldR(\btauhatp) \Big(  \realp{\boldUpsbb } \boldR(\btauhatp)  + \sigma^2  \Imatrix \Big)^{-1} \nonumber \\  
    &\qquad\times \left( \imp{\boldUpsbb} \boldone  + \sigma^2 \boldR(\btauhatp)^{-1} \bxihatp \right) ~.
\end{align}
The \ac{PN} estimates are updated as $\bxihatp \leftarrow \bxihatp + \bxideltahatp$.

\subsection{Computing the Residue}
Given the updated \ac{PN} estimates, the dictionary matrix $\widehat{\mathbf{\Phi}}^{(P)}$ in \eqref{eq_dict_matrix} is reconstructed, and the refined channel gains $\alphabhat^{(P)}$ are then computed using \eqref{eqn:opt_channel_gains}. The interference is subtracted to form the new residue:
\begin{align} \label{eq_residue_update}
    \yy^{(P)} &= \yy - \boldPhihat^{(P)} \alphabhat^{(P)} = \projnull{ \boldPhihat^{(P)} } \yy ~.
\end{align}
This residue is passed successively to subsequent iterations to search for weaker targets. The overall procedure is summarized in Algorithm~\ref{alg:multi_target_pn}.

\begin{algorithm}[t]
    \caption{Multi-Target \ac{OMP} Detection under Phase Noise}
    \label{alg:multi_target_pn}
    \begin{algorithmic}[1]
        \State \textbf{Input:} $\boldY$ (Eq.~\eqref{eq:matrix_model}), $\Pmax$, $\boldX$, threshold $\eta$, $\sigma^2$
        \State \textbf{Output:} $\{\tauhat_p,\nuhat_p,\bxihat_p,\alphahat_p\}_{p=0}^{P-1}$
        \State \textbf{Initialization:} $P= 0$, $\mathcal{A}= \varnothing$, $\yy = \mathrm{vec}(\boldY)$, $\yy^{(0)} = \yy$
        \While{$P < \Pmax$}
            \State \textbf{(a) Single-Target MAPRT Detection:}
            \State Run 2D-FFT on $\yy^{(P)}$ to find coarse peak $(\tauhat_P,\nuhat_P)$.
            \State Given $(\boldsymbol{\mu}^{(P)}(\tau), \boldsymbol{\Sigma}^{(P)}(\tau))$ conditioned on the delays and \ac{PN} estimates of the $P$ previously detected targets, jointly refine $(\tauhat_P, \nuhat_P)$ and estimate $\bxihat_P$ via Sec.~\ref{sec_single_det} \cite{keskin2023monostatic}.
            \State Compute target gain $\alphahat_P$ via~\eqref{eq_alpha_hat}.
            \State Compute $\llrlog(\yyp)$ based on \eqref{eq_hybrid_ml_map}.
            \State \textbf{(b) Threshold Test:}
            \If{$\llrlog(\yyp) \geq \eta$}
            \State $\mathcal{A} \gets \mathcal{A} \cup \{(\tauhat_P,\nuhat_P)\}$
            \State \textbf{(c) Joint Update \& Interference Cancellation:}
            \State Stack $\bxihat^{\,(P+1)} = [\bxihat_0, \dots, \bxihat_P]^\mathsf{T}$ and jointly update via \eqref{eq_pn_res_est_doppler}.
            \State Reconstruct $\widehat{\boldPhi}^{(P+1)}$ and compute $\alphahat^{(P+1)}$ via \eqref{eq_dict_matrix} and \eqref{eqn:opt_channel_gains}.
            \State Compute new residue $\yy^{(P+1)}$ via \eqref{eq_residue_update}.
            \State $P \gets P+1$
            \Else
             \State \textbf{break}
            \EndIf
        \EndWhile
        \State \textbf{Return:} $\{\tauhat_p,\nuhat_p,\bxihat_p,\alphahat_p\}_{p=0}^{P-1}$
    \end{algorithmic}
\end{algorithm}

\begin{remark}[Computational Complexity]
To avoid the cubic complexity of a dense direct solution of \eqref{eq_pn_res_est_doppler}, \ac{CG} solvers can exploit the Toeplitz-block-Toeplitz structure of the covariance sub-blocks in $\mathbf{R}(\boldsymbol{\tau}^{(P)})$ \cite{keskin2023monostatic}. Using FFT-based circulant embedding for the required matrix-vector products, the joint PN update at iteration $P$ scales as $\mathcal{O}\!\left(P^2MN\log(MN)\right)$ for a fixed number of \ac{CG} iterations. This avoids dense matrix inversion and, since $P_{\max}\ll NM$, remains tractable in the considered sparse-target regime.
\end{remark}


\section{Simulation Results}
\label{sec:simulation}

In this section, we evaluate the performance of the proposed multi-target \ac{OMP} algorithm through Monte Carlo simulations. 

\subsection{Simulation Setup and Benchmarks}

We consider a multi-target scenario with two targets: a strong target ($35$~m, $10$~m/s, $30$~dB SNR) and a weak target ($150$~m, $10$~m/s, SNR swept from $-25$ to $20$~dB). The received SNR of target $k$ is defined as $\snr_k\triangleq|\alpha_k|^2/(2\sigma^2)$, where $\alpha_k$ includes path loss and radar cross-section effects. The \ac{OFDM} system operates at a carrier frequency $f_c=28$~GHz with $N=64$ subcarriers, $M=8$ symbols, a subcarrier spacing of $\Delta f=195.3$~kHz, and a total bandwidth of $B=12.5$~MHz. The nominal range resolution is $\Delta R=c/(2B)\approx 12$~m; the targets are placed well beyond this resolution to focus on \ac{PN}-induced near--far masking rather than closely spaced-target resolution. The oscillator \ac{PN} is modeled using an \ac{FRO} with $\fdb=300$~kHz. For the \ac{OMP}-based algorithms, the detection threshold is fixed at $\eta=15.45$ (corresponding to an ideal \ac{PN}-free false alarm rate of $P_{\mathsf{FA}}\approx10^{-4}$).

The proposed algorithm is compared against the following benchmark schemes. All the benchmarks except the \ac{PN}-free one operate on the \ac{PN}-contaminated observation matrix in \eqref{eq:matrix_model}.
\begin{enumerate}
    \item \textbf{Ideal \ac{OMP} (PN-free):} An idealized \ac{PN}-free baseline where the \ac{OMP} algorithm operates on the \ac{PN}-free version of \eqref{eq:matrix_model} with $\mathbf{W}_k = \boldone_{N\times M}$.
   
    \item \textbf{Naive \ac{OMP} (PN-ignorant):} Standard \ac{OMP} with sequential target detection and subtraction without considering the presence of \ac{PN}.
    

    \item \textbf{2D-FFT (PN-ignorant):} The conventional \ac{OFDM} without successive cancellation, employing a 2D-CFAR detector to provide a practical adaptive baseline.
        
    \item \textbf{Proposed \ac{OMP} (PN-aware):} The algorithm in Section \ref{sec:mitigation_algorithm} sequentially detects targets and cancels their interference by jointly estimating target parameters and the \ac{PN} realization via ISAA at each iteration.
\end{enumerate}


\subsection{Visual Demonstration of \ac{ICI} Mitigation}
\begin{figure}[t]
        \begin{center}
        \vspace{-0.18in}
        \subfigure[]{
			 \label{fig:Before_Processing}
			 \includegraphics[width=0.42\textwidth]{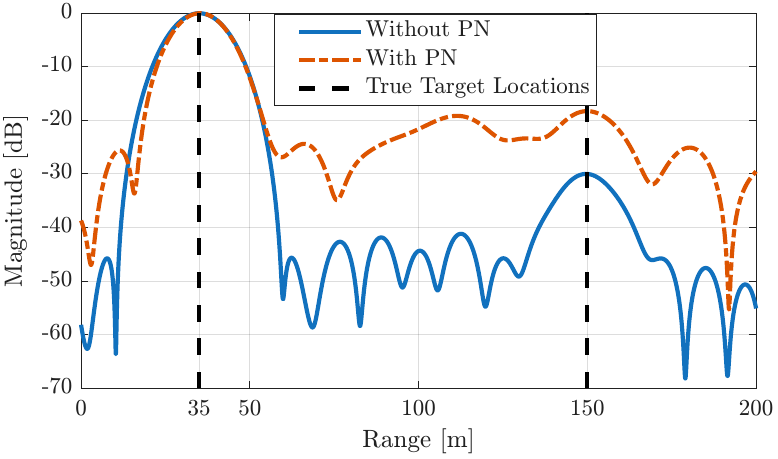}
		}
        \vspace{-1.5em}
        \subfigure[]{
			 \label{fig:Scenarios_Comparison}
			 \includegraphics[width=0.42\textwidth]{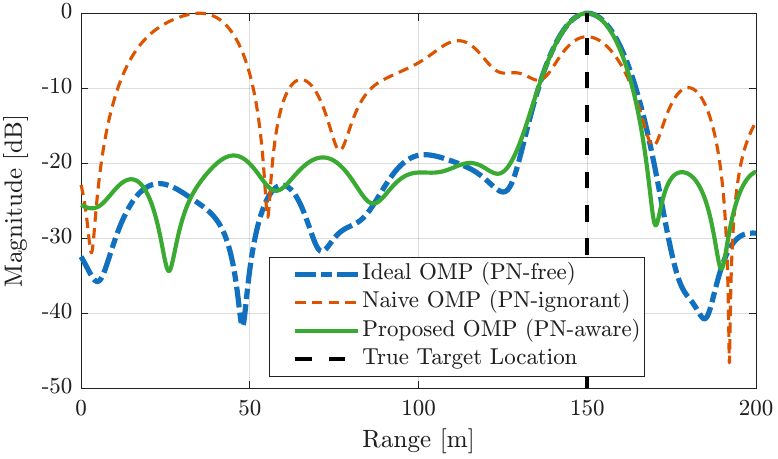}
		}
		
		\end{center}
        \caption{Visual demonstration of the multi-target \ac{ICI} masking problem and the proposed mitigation strategy for a weak target at an SNR of 0 dB and an oscillator with $\fdb=300$~kHz. \subref{fig:Before_Processing} Range profile of the raw received signal. \subref{fig:Scenarios_Comparison} Range profile of the residual signal after strong target cancellation.}
\label{fig:visual_demonstration}
        \vspace{-0.12in}
\end{figure}

To illustrate the multi-target \ac{PN} problem and the effectiveness of the proposed cancellation strategy, Fig.~\ref{fig:visual_demonstration} shows normalized range profiles. Here, a range profile denotes a one-dimensional range slice of the conventional 2-D FFT range--Doppler map at the target Doppler bin, with each profile normalized to its maximum ($0$~dB). We consider a weak-target SNR of $0$~dB and $f_{3\mathrm{dB}}=300$~kHz.

Fig.~\ref{fig:Before_Processing} illustrates the raw received signal before interference cancellation. In the idealized \ac{PN}-free scenario, both the strong and weak targets are distinctly visible. Under \ac{PN}, however, the strong target generates substantial \ac{ICI}, raising the surrounding interference floor by approximately $20$~dB and completely masking the weak target.

Fig.~\ref{fig:Scenarios_Comparison} shows the residual after the first cancellation step. The \ac{PN}-ignorant \ac{OMP} subtracts an uncompensated steering vector and therefore fails to reproduce the true \ac{ICI} footprint, leaving substantial residual interference and spurious peaks. In contrast, the proposed \ac{PN}-aware \ac{OMP} estimates the strong target's \ac{PN} realization, reconstructs its impaired signal, and suppresses the corresponding \ac{ICI}. The resulting residual approaches the ideal \ac{PN}-free baseline and successfully unmasks the weak target.


\subsection{Detection and Estimation Performance vs. SNR}

\begin{figure}[t]
        \begin{center}
        \vspace{-0.18in}
        \subfigure[]{
			 \label{fig:PD_snr_sweep}
			 \includegraphics[width=0.42\textwidth]{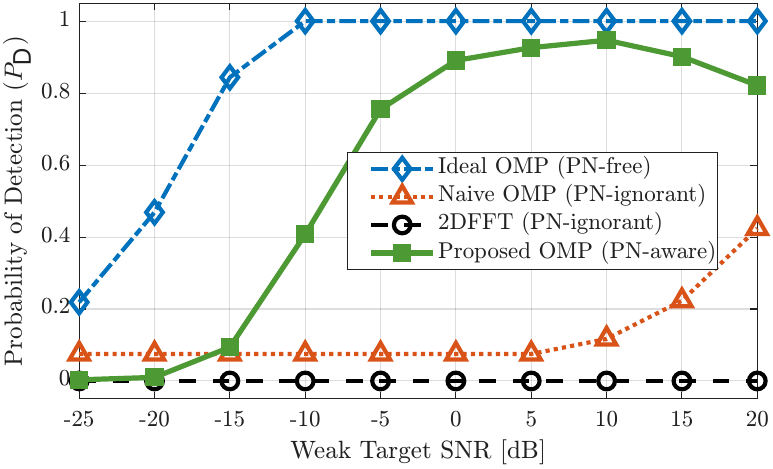}
			 \vspace{-1in}
		}
        \subfigure[]{
			 \label{fig:FDR_snr_sweep}
			 \includegraphics[width=0.42\textwidth]{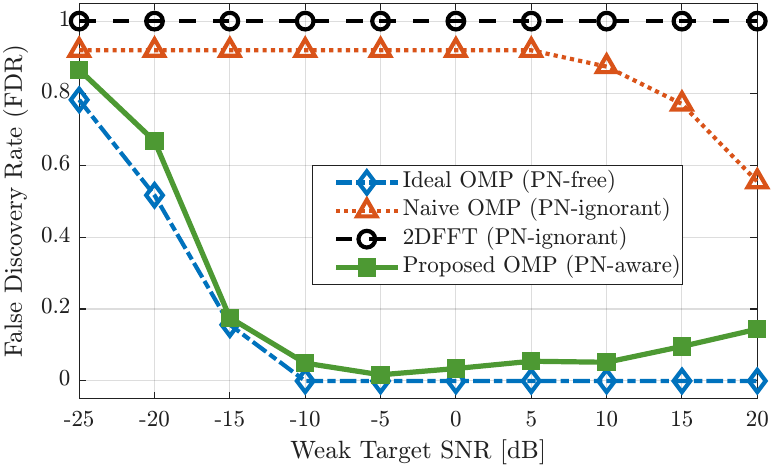}
		}
		
		\subfigure[]{
			 \label{fig:RMSE_snr_sweep}
			 \includegraphics[width=0.42\textwidth]{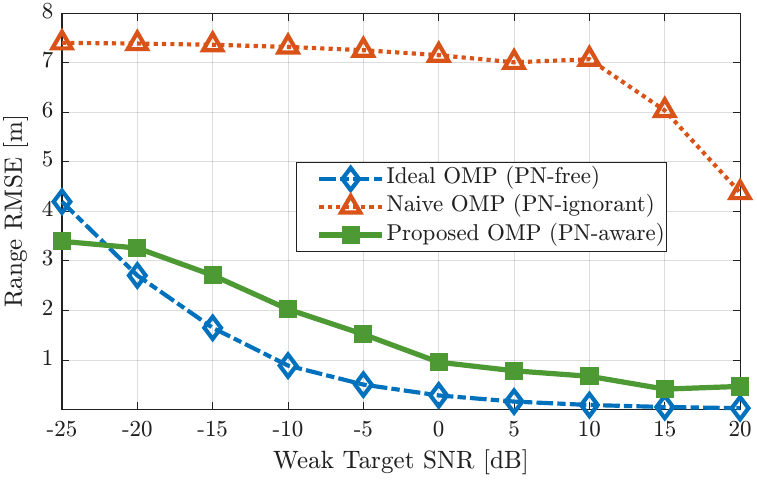}
		}
		
		\end{center}
		\vspace{-0.2in}
        \caption{\subref{fig:PD_snr_sweep} $P_{\mathsf{D}}$, \subref{fig:FDR_snr_sweep} FDR, and \subref{fig:RMSE_snr_sweep} Range RMSE with respect to SNR for \ac{FRO} with $\fdb = 300 \, \rm{kHz}$ (evaluated at a fixed threshold $\eta = 15.45$, computed from $P_{\mathsf{FA}} \approx 10^{-4}$).} 
        \label{fig:snr_sweep}
        \vspace{-0.12in}
\end{figure}

Fig.~\ref{fig:snr_sweep} evaluates the empirical probability of detection ($P_{\mathsf{D}}$), \ac{FDR}, and range \ac{RMSE} of the weak target as a function of its received \acs{SNR}. Following \cite{ray2011radar}, the empirical \ac{FDR} is defined as $V/(V+S)$, where $V$ and $S$ are the total false alarms and correct target detections over all Monte Carlo runs, respectively.

As shown in Fig.~\ref{fig:PD_snr_sweep} and Fig.~\ref{fig:FDR_snr_sweep}, the standard 2D-FFT and \ac{PN}-ignorant \ac{OMP} methods perform poorly under severe \ac{PN} impairments. The standard 2D-FFT fails to detect the weak target entirely ($P_{\mathsf{D}}\approx 0$) while suffering from a $100\%$ \ac{FDR}, meaning it only detects spurious noise and interference artifacts. Similarly, the \ac{PN}-ignorant \ac{OMP} algorithm struggles with an FDR exceeding $90\%$ and a $P_{\mathsf{D}}$ that remains severely degraded across the entire evaluated SNR regime. This shows that conventional iterative interference cancellation is inadequate, as subtracting an uncompensated steering vector leaves strong residual \ac{ICI} that forms a dense target-masking interference floor.

Conversely, the proposed \ac{PN}-aware \ac{OMP} algorithm effectively tracks and mitigates this multi-target phase variation. By accurately canceling the strong target's \ac{ICI} footprint, the proposed method rapidly recovers detection reliability. As seen in Fig.~\ref{fig:PD_snr_sweep}, it achieves a $P_{\mathsf{D}}$ of nearly $0.9$ at $0$ dB SNR, closely following the trajectory of the idealized \ac{PN}-free baseline, while simultaneously driving the FDR down to near-zero levels (Fig.~\ref{fig:FDR_snr_sweep}). The slight decrease in $P_{\mathsf{D}}$ and increase in FDR at $20$~dB SNR may be attributed to the increased interference from the secondary target, including \ac{PN}-induced \ac{ICI}, which weakens the validity of the single-target assumption in the first \ac{OMP} iteration, leading to less accurate strong-target echo reconstruction and cancellation. This effect is less pronounced in the \ac{PN}-free case.

Finally, Fig.~\ref{fig:RMSE_snr_sweep} shows the range estimation accuracy for the weak target. The range \ac{RMSE} is computed only over Monte Carlo realizations in which the weak target is successfully detected and is not reported when no successful detections occur. The relatively high \ac{RMSE} of the \ac{PN}-ignorant \ac{OMP} may be attributed to \ac{ICI} distorting the weak-target peak. In contrast, the proposed algorithm achieves substantially lower range \ac{RMSE}, demonstrating the benefits of \ac{PN} mitigation for parameter estimation. Since the \ac{RMSE} is conditional on successful detection, it should be interpreted alongside the corresponding detection probability.


\section{Conclusion}
\label{sec:conclusion}
In this paper, we addressed the severe performance degradation caused by oscillator \ac{PN} in multi-target \ac{OFDM}-based \ac{ISAC} systems. Because \ac{PN} destroys subcarrier orthogonality, the resulting \ac{ICI} from strong radar targets easily obscures weaker echoes. To solve this, we proposed a novel successive detection and parameter estimation algorithm based on the \ac{OMP} framework. By integrating a hybrid \ac{MAP} estimator into the iterative cancellation loop, the proposed algorithm jointly estimates the target parameters and the underlying \ac{PN} realizations. Simulation results confirm that the proposed approach effectively suppresses strong-target \ac{ICI}, avoids spurious detections, and successfully identifies weak targets that conventional FFT-based and \ac{PN}-ignorant methods fail to detect.




\bibliographystyle{IEEEtran}
\bibliography{References}

@ARTICLE{keskin2025fundamental,
  author={Keskin, Musa Furkan and Mojahedian, Mohammad Mahdi and Lacruz, Jesus O. and Marcus, Carina and Eriksson, Olof and Giorgetti, Andrea and Widmer, Joerg and Wymeersch, Henk},
  journal={IEEE Transactions on Wireless Communications}, 
  title={Fundamental Trade-Offs in Monostatic {ISAC}: A Holistic Investigation Toward {6G}}, 
  year={2025},
  volume={24},
  number={9},
  pages={7856-7873},
  doi={10.1109/TWC.2025.3563197}}

@article{dong2025communication,
  title={Communication-assisted sensing in {6G} networks},
  author={Dong, Fuwang and Liu, Fan and Lu, Shihang and Xiong, Yifeng and Zhang, Qixun and Feng, Zhiyong and Gao, Feifei},
  journal={IEEE Journal on Selected Areas in Communications},
  volume={43},
  number={4},
  pages={1371--1386},
  year={2025},
  publisher={IEEE}
}

@article{du2025toward,
  title={Toward {ISAC}-empowered vehicular networks: Framework, advances, and opportunities},
  author={Du, Zhen and Liu, Fan and Li, Yunxin and Yuan, Weijie and Cui, Yuanhao and Zhang, Zenghui and Masouros, Christos and Ai, Bo},
  journal={IEEE Wireless Communications},
  volume={32},
  number={2},
  pages={222--229},
  year={2025},
  publisher={IEEE}
}

@article{gonzalez2025six,
  title={Six integration avenues for {ISAC} in {6G} and beyond},
  author={Gonz{\'a}lez-Prelcic, Nuria and Tagliaferri, Dario and Keskin, Musa Furkan and Wymeersch, Henk and Song, Lingyang},
  journal={IEEE Vehicular Technology Magazine},
  volume={20},
  number={1},
  pages={18--39},
  year={2025},
  publisher={IEEE}
}

@article{ray2011radar,
  title={Radar target detection framework based on false discovery rate},
  author={Ray, Priyadip and Varshney, Pramod K},
  journal={IEEE Transactions on Aerospace and Electronic Systems},
  volume={47},
  number={2},
  pages={1277--1292},
  year={2011},
  publisher={IEEE}
}

@article{demir2006computing,
  title={Computing timing jitter from phase noise spectra for oscillators and phase-locked loops with white and $1/f $ noise},
  author={Demir, Alper},
  journal={IEEE Transactions on Circuits and Systems I: Regular Papers},
  volume={53},
  number={9},
  pages={1869--1884},
  year={2006},
  publisher={IEEE}
}

@article{liu2022integrated,
  title={Integrated sensing and communications: Toward dual-functional wireless networks for {6G} and beyond},
  author={Liu, Fan and Cui, Yuanhao and Masouros, Christos and Xu, Jie and Han, Tony Xiao and Eldar, Yonina C and Buzzi, Stefano},
  journal={IEEE Journal on Selected Areas in Communications},
  volume={40},
  number={6},
  pages={1728--1767},
  year={2022},
  publisher={IEEE}
}

@IEEEtranBSTCTL{IEEEexample:BSTcontrol,
CTLuse_forced_etal       = "yes",
CTLmax_names_forced_etal = "1",
CTLnames_show_etal       = "2" }

@article{armada2001understanding,
  title={Understanding the effects of phase noise in orthogonal frequency division multiplexing ({OFDM})},
  author={Armada, A Garcia},
  journal={IEEE Transactions on Broadcasting},
  volume={47},
  number={2},
  pages={153--159},
  year={2001},
  publisher={IEEE}
}

@article{keskin2023monostatic,
  title={Monostatic sensing with {OFDM} under phase noise: From mitigation to exploitation},
  author={Keskin, Musa Furkan and Wymeersch, Henk and Koivunen, Visa},
  journal={IEEE Transactions on Signal Processing},
  volume={71},
  pages={1363--1378},
  year={2023},
  publisher={IEEE}
}

@ARTICLE{SPM_PN_2019,  author={Gerstmair, M. and Melzer, A. and Onic, A. and Huemer, M.},  journal={IEEE Signal Processing Magazine},   title={On the Safe Road Toward Autonomous Driving: Phase Noise Monitoring in Radar Sensors for Functional Safety Compliance},   year={2019},  volume={36},  number={5},  pages={60-70},  doi={10.1109/MSP.2019.2902914}}

@INPROCEEDINGS{SC_OFDM_PN,  author={Schweizer, Benedikt and Schindler, Daniel and Knill, Christina and Hasch, Jurgen and Waldschmidt, Christian},  booktitle={2018 IEEE/MTT-S International Microwave Symposium - IMS},   title={On Hardware Implementations of Stepped-Carrier {OFDM} Radars},   year={2018},  volume={},  number={},  pages={891-894},  doi={10.1109/MWSYM.2018.8439179}}

@article{OFDM_JRC_PN_JLT_2022,
  title={{OFDM} radar and communication joint system using opto-electronic oscillator with phase noise degradation analysis and mitigation},
  author={Xue, Zhujun and Li, Shangyuan and Li, Jiading and Xue, Xiaoxiao and Zheng, Xiaoping and Zhou, Bingkun},
  journal={Journal of Lightwave Technology},
  volume={40},
  number={13},
  pages={4101--4109},
  year={2022}
}

@article{OFDM_PN_2024,
  title={On the Sensing Performance of {OFDM}-based {ISAC} under the Influence of Oscillator Phase Noise},
  author={de Oliveira, Lucas Giroto and Li, Yueheng and Geiger, Benedikt and Schmalen, Laurent and Zwick, Thomas and Nuss, Benjamin},
  journal={arXiv preprint arXiv:2410.13336},
  year={2024}
}

@Article{PN_2006,
  author   = {A. {Chorti} and M. {Brookes}},
  title    = {A Spectral Model for {RF} Oscillators With Power-Law Phase Noise},
  journal  = {IEEE Transactions on Circuits and Systems I: Regular Papers},
  year     = {2006},
  volume   = {53},
  number   = {9},
  pages    = {1989-1999},
  month    = {Sep.},
  issn     = {1549-8328},
  doi      = {10.1109/TCSI.2006.881182},
}

@article{ICI_OFDM_TSP_2020,
  title={Joint Range and Velocity Estimation With Intrapulse and Intersubcarrier {Doppler} Effects for {OFDM}-Based {RadCom} Systems},
  author={Zhang, F. and Zhang, Z. and Yu, W. and Truong, T.},
  journal={IEEE Transactions on Signal Processing},
  volume={68},
  pages={662--675},
  year={2020},
  publisher={IEEE}
}

@ARTICLE{MIMO_OFDM_ICI_JSTSP_2021,  author={Keskin, Musa Furkan and Wymeersch, Henk and Koivunen, Visa},  journal={IEEE Journal of Selected Topics in Signal Processing},   title={{MIMO-OFDM} Joint Radar-Communications: Is {ICI} Friend or Foe?},   year={2021},  volume={15},  number={6},  pages={1393-1408},  doi={10.1109/JSTSP.2021.3109431}}

@phdthesis{braun2014ofdm,
  title={{OFDM} radar algorithms in mobile communication networks},
  author={Braun, Martin},
  school={Karlsruhe Institute of Technology},
  year={2014}
}

@article{OFDM_ICI_TVT_2017,
  title={A novel intercarrier-interference free signal processing scheme for {OFDM} radar},
  author={Hakobyan, G. and Yang, B.},
  journal={IEEE Transactions on Vehicular Technology},
  volume={67},
  number={6},
  pages={5158--5167},
  year={2017},
  publisher={IEEE}
}

@ARTICLE{jointRadCom_review_TCOM,  author={Liu, Fan and Masouros, Christos and Petropulu, Athina P. and Griffiths, Hugh and Hanzo, Lajos},  journal={IEEE Transactions on Communications},   title={Joint Radar and Communication Design: Applications, State-of-the-Art, and the Road Ahead},   year={2020},  volume={68},  number={6},  pages={3834-3862},  doi={10.1109/TCOMM.2020.2973976}}

@Article{RadCom_Proc_IEEE_2011,
  author   = {C. {Sturm} and W. {Wiesbeck}},
  title    = {Waveform Design and Signal Processing Aspects for Fusion of Wireless Communications and Radar Sensing},
  journal  = {Proceedings of the IEEE},
  year     = {2011},
  volume   = {99},
  number   = {7},
  pages    = {1236-1259},
  month    = {July},
  issn     = {0018-9219},
  doi      = {10.1109/JPROC.2011.2131110},
}

@article{mallat1993matching,
  title={Matching pursuits with time-frequency dictionaries},
  author={Mallat, St{\'e}phane G and Zhang, Zhifeng},
  journal={IEEE Transactions on signal processing},
  volume={41},
  number={12},
  pages={3397--3415},
  year={1993},
  publisher={IEEE}
}

@ARTICLE{SPM_JRC_2019,
author={K. V. {Mishra} and M. R. {Bhavani Shankar} and V. {Koivunen} and B. {Ottersten} and S. A. {Vorobyov}},
journal={IEEE Signal Processing Magazine},
title={Toward Millimeter-Wave Joint Radar Communications: A signal processing perspective},
year={2019},
volume={36},
number={5},
pages={100-114},
doi={10.1109/MSP.2019.2913173},
ISSN={},
month={Sep.},}



\end{document}